\documentclass[conference]{IEEEtran}

\usepackage[utf8]{inputenc}
\usepackage[T1]{fontenc}
\usepackage{amsmath,amssymb}
\usepackage{booktabs}
\usepackage{multirow}
\usepackage{array}
\usepackage{graphicx}
\usepackage{xcolor}
\usepackage{listings}
\usepackage{xspace}
\usepackage{tikz}
\usetikzlibrary{positioning,arrows.meta,shapes.multipart,fit,calc,decorations.pathreplacing}
\usepackage{pgfplots}
\pgfplotsset{compat=1.18}
\usepackage{cite}
\usepackage{url}
\usepackage[hidelinks]{hyperref}
\usepackage{cleveref}
\hypersetup{
  pdftitle={Static Types, Fast Bytecode: Compile-Time Specialisation in a Reference-Counted Virtual Machine},
  pdfauthor={Ayushman Bhattacharya, Anwesha Chakraborty},
  pdfkeywords={bytecode interpreters, static typing, instruction specialisation, reference counting, copy-on-write, virtual machines, performance evaluation},
  pdfsubject={Programming Languages}}
\newcommand{\plum}{Plumlang\xspace}

\lstdefinelanguage{plum}{
  morekeywords={plant,root,branch,drop,tree,seed,good,bad,match,if,else,for,in,while,return,kind,trait,self,super},
  sensitive=true, morecomment=[l]{\#}, morestring=[b]",
}
\newcommand{\ncountRounds}{11}

\newcommand{\ngeoAppend}{1.58}

\newcommand{\ngeoBaseVsNodeJitless}{0.74}
\newcommand{\ngeoBaseVsPy}{1.29}
\newcommand{\ngeoCalls}{2.15}
\newcommand{\ngeoFields}{1.91}
\newcommand{\ngeoFinal}{2.81}
\newcommand{\ngeoFinalHi}{2.84}
\newcommand{\ngeoFinalLo}{2.81}
\newcommand{\ngeoInstrRatio}{2.49}
\newcommand{\ngeoOperands}{1.32}
\newcommand{\ngeoRefcounts}{2.36}
\newcommand{\ngeoVsNode}{0.65}

\newcommand{\ngeoVsNodeJitless}{2.09}

\newcommand{\ngeoVsPy}{3.63}
\newcommand{\ngeoVsPyHi}{3.66}
\newcommand{\ngeoVsPyLo}{3.61}
\newcommand{\nipcBase}{3.70}
\newcommand{\nipcFinal}{4.19}
\newcommand{\nloopFixGain}{2.88}
\newcommand{\nloopIpcBase}{4.43}
\newcommand{\nloopIpcFinal}{4.15}
\newcommand{\nloopIpcPre}{2.12}
\newcommand{\nloopIratioFinal}{4.19}
\newcommand{\nloopIratioPre}{2.84}
\newcommand{\nloopSpeedupFinal}{3.92}
\newcommand{\nloopSpeedupPre}{1.36}
\newcommand{\nmaxFinal}{7.09}
\newcommand{\nmaxFinalBench}{textbuild}
\newcommand{\nmaxSpread}{7.8}
\newcommand{\nmaxVsPy}{10.52}
\newcommand{\nmaxVsPyBench}{loop}
\newcommand{\nmedianSpread}{0.4}

\newcommand{\nminVsPy}{1.03}
\newcommand{\nminVsPyBench}{jsondoc}
\newcommand{\nnanCycCart}{+6.2}
\newcommand{\nnanCycCollatz}{+16.4}
\newcommand{\nnanCycDispatch}{-5.3}

\newcommand{\nnanCycMandelbrot}{+1.3}

\newcommand{\nnanCycTextbuild}{-8.7}
\newcommand{\nnanCycWords}{-5.1}

\newcommand{\nnanInsCollatz}{+21.2}

\newcommand{\nnanInsMandelbrot}{-8.7}

\newcommand{\nnanInstr}{+6.0}

\newcommand{\nnanMemJsondoc}{-11.6}

\newcommand{\nnanMemTextbuild}{-16.0}
\newcommand{\nnanMemWords}{-9.0}
\newcommand{\nnanTime}{0.0}

\newcommand{\nrounds}{11}
\newcommand{\nsCartAppend}{1.27}

\newcommand{\nsCartFields}{2.72}

\newcommand{\nsCollatzFinal}{4.37}

\newcommand{\nsCollatzRefcounts}{2.93}
\newcommand{\nsDispatchAppend}{1.13}

\newcommand{\nsDispatchFields}{3.53}

\newcommand{\nsFibCalls}{3.36}
\newcommand{\nsFibFields}{1.47}

\newcommand{\nsJsondocFinal}{1.07}

\newcommand{\nsListsCalls}{1.50}

\newcommand{\nsListsRefcounts}{2.16}

\newcommand{\nsLoopFinal}{3.92}

\newcommand{\nsLoopRefcounts}{1.36}

\newcommand{\nsStringsCalls}{1.03}

\newcommand{\nsStringsRefcounts}{1.76}
\newcommand{\nsTextbuildAppend}{7.21}

\newcommand{\nsWordsFinal}{1.16}

\begin{document}

\title{Static Types, Fast Bytecode: Compile-Time Specialisation in a Reference-Counted Virtual Machine}

\author{
\IEEEauthorblockN{Ayushman Bhattacharya}
\IEEEauthorblockA{Elixpo\\
ayushman.elixpo@gmail.com}
\and
\IEEEauthorblockN{Anwesha Chakraborty}
\IEEEauthorblockA{Elixpo\\
anwesha.elixpo@gmail.com}
}

\maketitle

\begin{abstract}
Virtual machines for dynamically typed languages recover type information while a program runs, through
inline caches, quickening or just-in-time compilation. A statically typed language has that information
before the first instruction executes. We ask how much of a bytecode interpreter's overhead a compiler can
remove using static facts alone, with no profiling, no self-modifying bytecode and no JIT, in a virtual
machine that manages memory by reference counting with copy-on-write. We present a taxonomy of
compile-time specialisation organised by the fact that licenses each transformation (local types,
whole-program facts, ownership and representation), ten specialisations implemented in the
\plum language, and a cost model that predicts where they pay. On eleven benchmarks, measured cumulatively
with hardware counters and bootstrap confidence intervals, the specialisations cut retired instructions by
\ngeoInstrRatio$\times$ and make the interpreter \ngeoFinal$\times$ faster than its baseline (up to
\nmaxFinal$\times$), \ngeoVsPy$\times$ faster than CPython~3.14 and \ngeoVsNodeJitless$\times$ faster than
Node.js without its JIT. Speedups track instruction counts, with one instructive exception: a conditional move chosen by the C
compiler, invisible in the instruction count, cost a tight loop more than half its speed. NaN-boxed 8-byte values, a standard technique, turn out
no faster once instructions are typed, while saving up to 40\% of memory: compact values must be
justified by memory, not by speed.

\end{abstract}


\section{Introduction}\label{sec:intro}

\IEEEPARstart{A}{} bytecode interpreter spends much of its time on work that is not the program's: decoding
instructions, moving operands between the stack and local slots, checking the types of values, and
updating reference counts. Implementations of dynamically typed languages have long recovered some of this
cost by learning about the program while it runs. Smalltalk systems cached method lookups at call sites
\cite{deutsch1984}, polymorphic inline caches generalised the idea \cite{holzle1991}, quickening rewrites
generic instructions into specialised ones once operand types have been observed \cite{brunthaler2010},
and CPython has adopted a specialising adaptive interpreter on the same principle \cite{pep659}. Beyond
the interpreter, tracing and partial-evaluation JIT compilers specialise whole regions of code to the
types seen at run time \cite{gal2009,bolz2009,wurthinger2012}, and recent work makes such compilers cheap
enough to build from templates \cite{xu2021,pep744}.

A statically typed language starts from a different position. Before the first instruction runs, its type
checker has proven the type of every expression, and the compiler knows the whole program's class
hierarchy. The information that run-time specialisation works to discover is already present at compile
time. The question this paper asks is how much of the interpreter's overhead a compiler can remove using
that information alone, with no profiling, no self-modifying bytecode and no JIT, and which overheads
remain.

We study this question in \plum, a statically typed, memory-safe language whose implementation is a
compiler to bytecode and a stack-based virtual machine (VM) written in C \cite{plumlang}. Two properties
of \plum shape the answer. First, its VM manages memory by reference counting with copy-on-write value
semantics rather than with a tracing collector. Every copy of a heap value touches a count, which adds
cost, but a count of one also proves that a value has a single owner, which permits in-place updates
that are otherwise unsafe. Second, \plum's planned concurrency model runs isolates on several threads
that share compiled code. Bytecode must therefore never change after compilation, which rules out
quickening and inline caches and makes compile-time specialisation the only kind available.

\subsection{Contributions}
This paper makes the following contributions.
\begin{enumerate}
  \item A \emph{taxonomy} of compile-time specialisations for a statically typed bytecode VM, organised by
    the fact that licenses each one: a local type fact, a whole-program fact, an ownership fact
    confirmed by a reference count at run time, or a choice of value representation
    (\cref{sec:intro-taxonomy}).
  \item The \emph{design and implementation} of ten specialisations in a production VM, each stated as
    a rule from a typed program fragment to a shorter instruction sequence, together with the evidence
    that it preserves results, error messages and stack traces exactly (\cref{sec:design}).
  \item A \emph{cost model} that separates dispatch, operand traffic, reference-count updates and
    useful work, and that predicts which specialisations pay (\cref{sec:model}).
  \item An \emph{evaluation} on eleven benchmarks that measures each specialisation cumulatively, with
    retired-instruction counts, cycles with confidence intervals, and peak memory,
    and compares the result with CPython and with Node.js with and without its JIT
    (\cref{sec:eval}).
  \item A \emph{negative result}: 8-byte NaN-boxed values, a standard technique in dynamic VMs, do not
    speed up a VM whose instruction stream is already typed, although they reduce memory use by up to
    40\% (\cref{sec:design-nanbox,sec:eval-nanbox}).
\end{enumerate}

\subsection{A taxonomy of specialisation}\label{sec:intro-taxonomy}
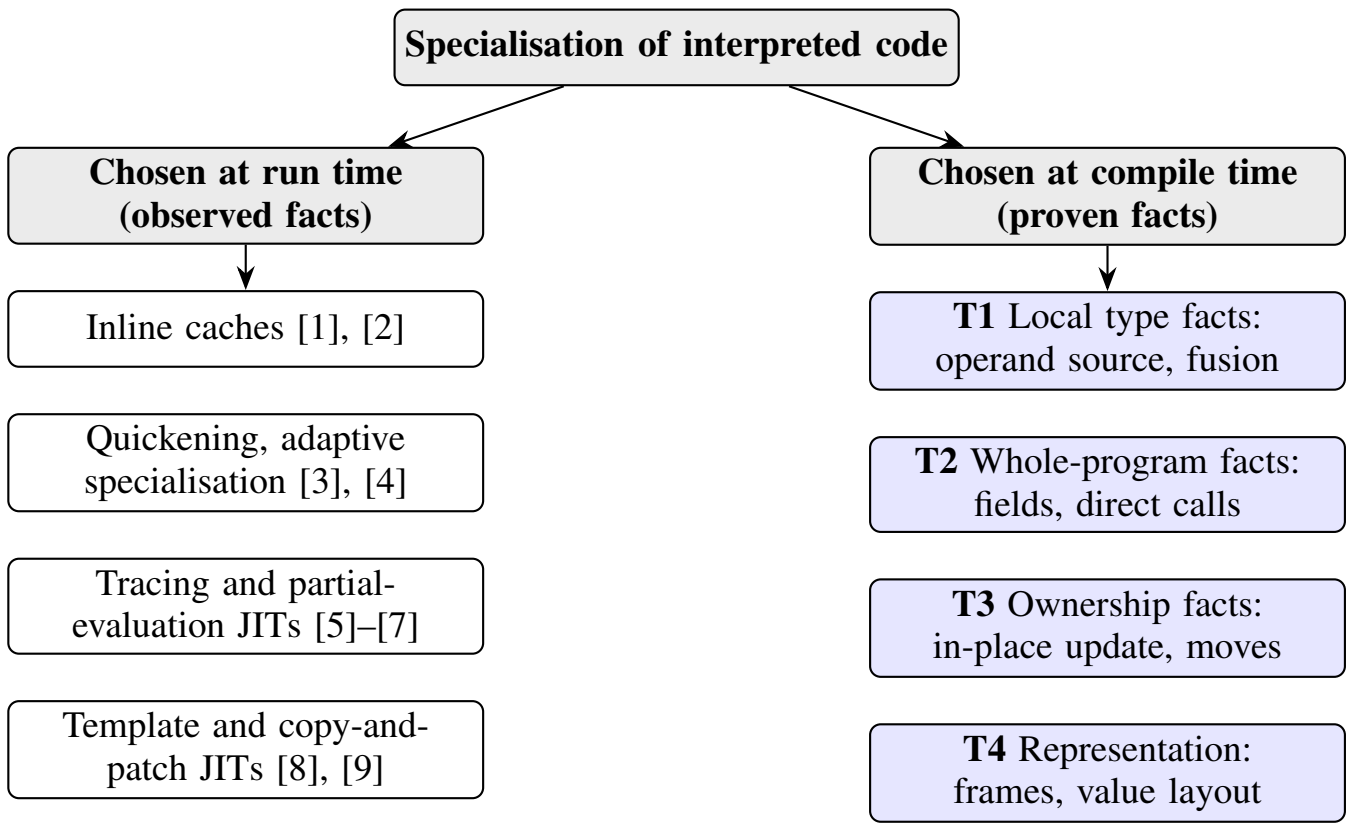
\begin{figure}[t]
\centering
\begin{tikzpicture}[
  node distance=3mm and 2mm,
  box/.style={draw, rounded corners=2pt, align=center, font=\scriptsize, inner sep=2pt, minimum height=5mm},
  head/.style={box, fill=black!8, font=\scriptsize\bfseries},
  ours/.style={box, fill=blue!10},
  arr/.style={-{Stealth[length=1.6mm]}, thin}]
\node[head] (root) {Specialisation of interpreted code};
\node[head, below left=4mm and -6mm of root, text width=3.0cm] (rt) {Chosen at run time\\(observed facts)};
\node[head, below right=4mm and -6mm of root, text width=3.0cm] (ct) {Chosen at compile time\\(proven facts)};
\draw[arr] (root) -- (rt); \draw[arr] (root) -- (ct);
\node[box, below=of rt, text width=3.0cm] (ic) {Inline caches \cite{deutsch1984,holzle1991}};
\node[box, below=of ic, text width=3.0cm] (q) {Quickening, adaptive\\specialisation \cite{brunthaler2010,pep659}};
\node[box, below=of q, text width=3.0cm] (jit) {Tracing and partial-\\evaluation JITs \cite{gal2009,bolz2009,wurthinger2012}};
\node[box, below=of jit, text width=3.0cm] (cp) {Template and copy-and-\\patch JITs \cite{xu2021,pep744}};
\node[ours, below=of ct, text width=3.0cm] (t1) {\textbf{T1} Local type facts:\\operand source, fusion};
\node[ours, below=of t1, text width=3.0cm] (t2) {\textbf{T2} Whole-program facts:\\fields, direct calls};
\node[ours, below=of t2, text width=3.0cm] (t3) {\textbf{T3} Ownership facts:\\in-place update, moves};
\node[ours, below=of t3, text width=3.0cm] (t4) {\textbf{T4} Representation:\\frames, value layout};
\draw[arr] (rt) -- (ic); \draw[arr] (ct) -- (t1);
\end{tikzpicture}
\caption{Where compile-time specialisation sits. Run-time techniques (left) must be able to undo a choice;
the classes studied here (right, shaded) rely on facts the compiler has proven, except T3, whose
instruction tests a uniqueness fact with one comparison.}
\label{fig:taxonomy}
\end{figure}

Specialisation techniques differ in two respects: \emph{when} the specialised code is chosen, and
\emph{which fact} justifies the choice. \Cref{fig:taxonomy} arranges the techniques discussed in this
paper along these two axes, and \cref{tab:taxonomy} lists the classes of compile-time specialisation
that we use. Run-time techniques (left) observe types and targets and must be able to undo a choice
when the observation stops holding: a quickened instruction falls back to the generic one, and a JIT
deoptimises. Compile-time techniques (right) rely on facts that cannot stop holding, so they need no
fallback. The one exception is ownership. Whether a value has a single owner is not known statically
in general, so the compiler chooses an instruction that \emph{tests} uniqueness with one comparison and
takes the in-place path when it holds; the choice of instruction is static, and only its fast path is
conditional.

\begin{table}[t]
\centering
\caption{Classes of compile-time specialisation in \plum}
\label{tab:taxonomy}
\scriptsize
\begin{tabular}{@{}l >{\raggedright\arraybackslash}p{2.3cm} >{\raggedright\arraybackslash}p{2.0cm} l@{}}
\toprule
Class & Licensing fact & Removes & Section \\
\midrule
T1 & operand types proven by the checker & stack traffic, boolean values, tag checks, dispatch & \ref{sec:design-operands}--\ref{sec:design-inplace}, \ref{sec:design-super} \\
T2 & no override exists anywhere in the program; fixed field order & method lookup, receiver count updates & \ref{sec:design-fields}--\ref{sec:design-calls} \\
T3 & count is 1 and not frozen (tested); last use of a local; a slot's own reference & copies, count updates & \ref{sec:design-append}, \ref{sec:design-moves} \\
T4 & callee and arity known; value types known & frame setup, return work, tag words & \ref{sec:design-frames}, \ref{sec:design-nanbox} \\
\bottomrule
\end{tabular}
\end{table}

\subsection{Organisation}
\Cref{sec:related} surveys run-time and compile-time specialisation, interpreter design and
reference counting. \Cref{sec:background} describes \plum and its VM and introduces the cost model.
\Cref{sec:design} presents the specialisations class by class. \Cref{sec:eval} evaluates them, and
\cref{sec:conclusion} concludes and outlines future work.

\section{Related Work and Literature Survey}\label{sec:related}

\Cref{tab:survey} summarises the work closest to ours along the dimensions that matter for this paper:
when specialisation happens, what information drives it, how memory is managed, and whether the
executable code changes while it runs. We discuss the four strands in turn.

\subsection{Run-time specialisation}
Inline caching began with the Smalltalk-80 implementation of Deutsch and Schiffman \cite{deutsch1984},
which cached the target of a send at the call site, and polymorphic inline caches extended it to sites
with several receiver classes \cite{holzle1991}. Brunthaler's quickening rewrites a generic instruction
into a type-specialised one after observing its operands, and combines this with inline caching inside
the interpreter \cite{brunthaler2010}. CPython~3.11 adopted the same design as the specialising adaptive
interpreter \cite{pep659}: instructions specialise and despecialise in place, guarded by type and
version checks. All of these write to the code they execute, and all must keep a generic path for when
a guard fails.

\subsection{Just-in-time compilation}
Trace-based JITs record hot loops and compile them for the types observed \cite{gal2009}; PyPy applies
tracing to the interpreter itself \cite{bolz2009}, and Truffle specialises self-optimising AST
interpreters before compiling them by partial evaluation \cite{wurthinger2012}. Copy-and-patch
compilation generates machine code by stitching precompiled templates \cite{xu2021} and underlies
CPython's experimental JIT \cite{pep744}. JITs reach far higher peak performance than any interpreter,
at the price of warm-up, memory and engineering effort, and their performance can be hard to measure
reliably \cite{barrett2017}. Our work deliberately stays within the interpreter: we ask what static
information buys before any of this machinery is added.

\subsection{Static types for speed}
Static Python, used in production at Instagram, gives sound meaning to Python type annotations and uses
them to emit typed operations that its runtime executes without dynamic checks \cite{lu2023}. Pallene
is a typed subset of Lua compiled ahead of time to C, intended as a fast companion to the dynamically
typed language \cite{gualandi2020}. Both confirm that types pay off, but both target an existing dynamic
runtime with a tracing collector, whereas \plum is statically typed throughout and its VM was designed
for typed bytecode from the start. Closest in spirit is the classic comparison of stack and register
VMs \cite{shi2008}, the design of Lua~5's register VM \cite{lua5}, superoperators and superinstructions
\cite{proebsting1995,casey2007}, and the study of dispatch costs in efficient interpreters
\cite{ertl2003,rohou2015}; we take these as the baseline knowledge on which
typed specialisation builds.

\subsection{Reference counting and in-place update}
Reference counting goes back to Collins \cite{collins1960}. Lean~4 showed that counts can be optimised
for purely functional programs by borrowing parameters and by reusing objects whose count is one
\cite{ullrich2019}. Perceus makes counting precise and garbage-free and turns unique ownership into
in-place reuse \cite{reinking2021}; frame-limited reuse refines when reuse is safe \cite{lorenzen2022},
and fully in-place functional programming makes it a language guarantee \cite{lorenzen2023}. CPython has
moved the other way at the edges, making some objects immortal so their counts need never change
\cite{pep683}, and removing the global lock changes how counts are maintained across threads
\cite{pep703}. These works compile to native code or optimise a functional core language; we apply the
uniqueness test inside a bytecode VM for an imperative language with copy-on-write value semantics.

\subsection{Value representation}
Packing type tags into unused bits of a machine word is an old idea \cite{gudeman1993}, and NaN boxing,
which stores non-float values in the payload of a quiet NaN, is common in dynamic-language VMs. Its
benefit is usually argued from the tag checks and memory traffic it saves. We show in
\cref{sec:design-nanbox} that when typed instructions have already removed the tag checks, the
remaining benefit is memory, not speed.

\begin{table*}[t]
\centering
\caption{Literature survey: specialisation in language implementations}
\label{tab:survey}
\scriptsize
\begin{tabular}{@{}p{3.3cm} l p{3.4cm} l l p{4.4cm}@{}}
\toprule
Work & Decided & Information used & Memory & Code changes & Limitation relative to this work \\
\midrule
Smalltalk-80 inline caches \cite{deutsch1984} & run time & observed receiver class & tracing GC & yes & needs guards and a miss path \\
Polymorphic inline caches \cite{holzle1991} & run time & observed receiver classes & tracing GC & yes & per-site mutable state \\
Quickening \cite{brunthaler2010} & run time & observed operand types & RC (CPython) & yes & generic fallback in every instruction \\
CPython adaptive interpreter \cite{pep659} & run time & observed types, versions & RC & yes & guards; despecialisation \\
TraceMonkey \cite{gal2009} & run time (JIT) & recorded traces & tracing GC & native code & warm-up; side exits \\
PyPy \cite{bolz2009} & run time (JIT) & traces of the interpreter & tracing GC & native code & warm-up; memory \\
Truffle \cite{wurthinger2012} & run time (JIT) & AST node specialisation & tracing GC (JVM) & yes & warm-up; large runtime \\
Copy-and-patch \cite{xu2021,pep744} & run time (JIT) & bytecode, templates & RC (CPython) & native code & machine-code generation \\
Static Python \cite{lu2023} & compile time & sound annotations & RC (CPython) & no$^{\dagger}$ & gradual: checks at typed/untyped boundary \\
Pallene \cite{gualandi2020} & compile time & static types & tracing GC (Lua) & no (AOT to C) & subset of a dynamic language \\
Lean 4 RC \cite{ullrich2019} & compile time & borrowing, uniqueness & RC & no (AOT) & purely functional core \\
Perceus, FBIP \cite{reinking2021,lorenzen2022,lorenzen2023} & compile time & ownership, reuse & RC & no (AOT) & functional; native code \\
\midrule
\textbf{This work (\plum)} & \textbf{compile time} & \textbf{static types, whole program, tested uniqueness} & \textbf{RC + COW} & \textbf{no} & interpreter only; no JIT \\
\bottomrule
\end{tabular}\\[2pt]
\raggedright\scriptsize $^{\dagger}$Static Python runs inside a runtime (Cinder) whose other code may still be specialised at run time.
\end{table*}

\section{\plum and Its Virtual Machine}\label{sec:background}

This section describes the parts of \plum that the specialisations rely on, and then introduces a
simple cost model of interpretation that explains which overheads a compiler can remove.

\subsection{The language}
\plum has \texttt{int}, a 64-bit signed integer whose arithmetic raises an error on overflow;
\texttt{float}; \texttt{bool}; \texttt{str}; and \texttt{none}. It has optional types \texttt{T?};
lists, maps and sets; first-class functions and closures; \emph{trees}, which are classes with single
inheritance; \emph{traits}, which are interfaces with default methods; and \emph{kinds}, which are
tagged unions. The type of every expression is known after checking, and the only implicit conversion
is from \texttt{int} to \texttt{float}. A module-level function cannot be reassigned; the checker
rejects such an assignment. The left of \cref{fig:account} shows a small program with a tree, a method
and a loop.

\subsection{Values and memory}
Numbers, booleans, \texttt{none}, strings, collections and kind values have \emph{value semantics}:
assigning or passing one behaves as a copy. Tree objects are references. Memory is reclaimed by
reference counting \cite{collins1960}, with no tracing collector, so an object is freed as soon as its
last reference disappears; cycles between objects are broken with \texttt{weak} fields, and a leak
checker reports any that remain. Value semantics are implemented with copy-on-write: a copy shares the
underlying data, and the first update through a reference whose count exceeds one copies it.

A VM value is a 16-byte tagged union of a type tag and one of a \texttt{bool}, an \texttt{int64\_t}, a
\texttt{double} or a pointer to a heap object. Every heap object starts with a 32-bit count, a type byte
and a flags byte. The \emph{frozen} flag marks objects that are never updated in place whatever their
count; the compiler freezes its constant strings. A holder may therefore update an object in place
exactly when
\begin{equation}
  \mathit{unique}(o) \;\equiv\; \mathit{rc}(o) = 1 \;\wedge\; \neg\,\mathit{frozen}(o),
  \label{eq:unique}
\end{equation}
which costs one load and one comparison.

\subsection{Compilation and execution}
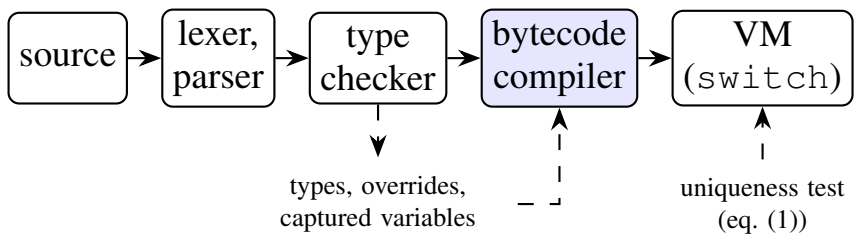
\begin{figure}[t]
\centering
\begin{tikzpicture}[
  node distance=2.2mm,
  st/.style={draw, rounded corners=2pt, font=\scriptsize, align=center, minimum height=6mm, inner sep=2pt},
  spec/.style={st, fill=blue!10},
  arr/.style={-{Stealth[length=1.5mm]}, thin}]
\node[st] (src) {source};
\node[st, right=of src] (parse) {lexer,\\parser};
\node[st, right=of parse] (chk) {type\\checker};
\node[spec, right=of chk] (cmp) {bytecode\\compiler};
\node[st, right=of cmp] (vm) {VM\\(\texttt{switch})};
\foreach \a/\b in {src/parse, parse/chk, chk/cmp, cmp/vm} \draw[arr] (\a) -- (\b);
\node[font=\tiny, align=center, below=3.5mm of chk, text width=1.6cm] (facts) {types, overrides,\\captured variables};
\draw[arr, dashed] (chk.south) -- (facts.north);
\draw[arr, dashed] (facts.east) -| (cmp.south);
\node[font=\tiny, align=center, below=3.5mm of vm, text width=1.6cm] (rt) {uniqueness test\\(\cref{eq:unique})};
\draw[arr, dashed] (rt.north) -- (vm.south);
\end{tikzpicture}
\caption{The \plum toolchain. The checker's facts (dashed) drive instruction selection in the compiler
(shaded); the VM only tests ownership, never types.}
\label{fig:pipeline}
\end{figure}

\Cref{fig:pipeline} shows the toolchain. The checker annotates every expression with its type; the
compiler turns each function, and each module's top level, into a \emph{chunk}: a byte array in which
every instruction is a one-byte opcode followed by 16-bit operands, a constant pool, and run-length
encoded line numbers for error messages and stack traces. The VM is a stack machine. A function's
parameters and locals occupy numbered slots in its frame, and module-level names occupy global slots.
The interpreter is one loop that dispatches with a \texttt{switch}. Every value on the stack, in a slot
or in a constant pool owns one reference, so pushing, storing and popping a heap value adjusts its count.

Compiled code is immutable. The VM has no quickening, no inline caches and no per-call-site state,
because \plum's concurrency design runs isolates on several threads that share bytecode
\cite{plumlang}. Every decision described in \cref{sec:design} is therefore made by the compiler.

\subsection{The baseline}
Our baseline is release 2.1.4. It already used the checker's results for one purpose: the
\emph{operation} of each instruction is typed, so \texttt{a + b} compiles to \texttt{ADD\_INT},
\texttt{ADD\_FLOAT} or a string concatenation, and the VM never inspects a tag to decide what to do. It
did not use types to decide where operands come from, how fields and methods are reached, or when a
value may be updated in place. It had 114 instructions; after the work in this paper the VM has 183.

\subsection{A cost model of interpretation}\label{sec:model}
Let a run of a program execute $N$ instructions. We split its time into four parts:
\begin{equation}
  T \;\approx\; N\,c_d \;+\; M\,c_m \;+\; R\,c_r \;+\; W,
  \label{eq:cost}
\end{equation}
where $c_d$ is the average cost of fetching, decoding and dispatching an instruction; $M$ is the number
of operand moves between the stack, slots and constants, at cost $c_m$ each; $R$ is the number of
reference-count updates, at cost $c_r$; and $W$ is the work the program asked for (the arithmetic, the
allocation, the string copying). A specialisation $s$ that replaces a sequence of $k_s$ instructions by
one, executed $f_s$ times, changes the time by
\begin{equation}
  \Delta T_s \;\approx\; -f_s\big[(k_s-1)\,c_d + \Delta M_s\,c_m + \Delta R_s\,c_r\big] \;+\; \delta_s,
  \label{eq:delta}
\end{equation}
where $\Delta M_s$ and $\Delta R_s$ are the moves and count updates it avoids per execution and
$\delta_s$ is its indirect cost: a larger interpreter loop, more instruction-cache pressure, or a
different code layout. Typed specialisation attacks the first three terms of \cref{eq:cost} and leaves
$W$ unchanged. \Cref{eq:delta} predicts that it pays in proportion to how often the replaced sequence
runs, and that it can lose when $\delta_s$ dominates, which is what we observe for NaN boxing in
\cref{sec:eval-nanbox}. Since $W$ is untouched, a program dominated by library work (string
formatting, hashing, parsing) should gain little from any specialisation, and this too is borne out.

\section{Method: Compile-Time Specialisation}\label{sec:design}

Each specialisation replaces a generic instruction sequence with a shorter one that the VM executes with
fewer dispatches, fewer operand moves or fewer count updates, the first three terms of \cref{eq:cost}.
\Cref{tab:catalogue} lists them with the fact that licenses each one, and \cref{fig:account} shows several
acting together on one function. Three rules hold for all of them:
\begin{enumerate}
  \item \emph{Equivalence.} The specialised form produces the same results and raises the same errors,
    at the same source line, as the generic sequence, so stack traces are unchanged.
  \item \emph{No fallback.} The choice is made once, by the compiler, from a fact that cannot later
    become false; nothing is guarded, rewritten or undone at run time.
  \item \emph{Immutability.} Bytecode is never written after compilation (\cref{sec:background}).
\end{enumerate}

\begin{table}[t]
\centering
\caption{Catalogue of specialisations (class from \cref{tab:taxonomy})}
\label{tab:catalogue}
\scriptsize
\begin{tabular}{@{}l l >{\raggedright\arraybackslash}p{2.5cm} l@{}}
\toprule
Specialisation & Class & Example & Replaces \\
\midrule
Operand from instruction & T1 & \texttt{i + 1} $\to$ \texttt{ADD\_INT\_LK} & 3 instr. \\
Compare and jump & T1 & \texttt{while i < n} $\to$ \texttt{JUMP\_IF\_NOT\_\allowbreak{}LT\_INT} & 2 instr. \\
In-place variable update & T1 & \texttt{n += 1} $\to$ \texttt{LOCAL\_ADD\_INT\_K} & 4 instr. \\
In-place string append & T3 & \texttt{s += t} $\to$ \texttt{APPEND\_LOCAL} & copy of \texttt{s} \\
Field of a local & T2 & \texttt{self.x} $\to$ \texttt{GET\_FIELD\_L} & 2 instr., 2 RC \\
Field update & T2 & \texttt{self.c += 1} $\to$ \texttt{FIELD\_ADD\_INT\_K} & 5 instr. \\
Direct method call & T2 & \texttt{a.m()} $\to$ \texttt{CALL\_METHOD} & table lookup \\
Known-callee call & T4 & \texttt{f(x)} $\to$ \texttt{CALL\_GLOBAL} & 1 instr., checks \\
Self tail call & T4 & \texttt{return f(..)} $\to$ \texttt{TAIL\_SELF} & a frame \\
Borrowed read & T3 & \texttt{xs[i]} $\to$ \texttt{INDEX\_LIST\_LL} & 3 instr., 2 RC \\
Move on last use & T3 & \texttt{f(xs)}, last read $\to$ \texttt{MOVE\_LOCAL} & a copy, 2 RC \\
Fused test & T1 & \texttt{if x \% k == 0} $\to$ \texttt{JUMP\_IF\_NOT\_\allowbreak{}MOD\_EQ0\_LK} & 2 instr. \\
Bottom-tested loop & T1 & \texttt{while i < n} $\to$ \texttt{LOOP\_IF\_LT\_INT\_LK} & 2 instr. \\
\bottomrule
\end{tabular}
\end{table}

\subsection{T1: operands from the instruction}\label{sec:design-operands}
In a stack machine, \texttt{i + 1} pushes \texttt{i}, pushes the constant, and adds. When the checker has
proven both operands \texttt{int} (or both \texttt{float}) and one of them is a literal or a local, the
compiler names it in the instruction. Three forms exist: \texttt{\_K}, where the right operand is a
constant (\texttt{n \% 2} is \texttt{MOD\_INT\_K}); \texttt{\_L}, where it is a local (\texttt{x * y} is
\texttt{MUL\_FLOAT\_L}); and \texttt{\_LK}, a local and a constant with the result pushed (\texttt{i + 1}
is \texttt{ADD\_INT\_LK}). Types keep the family small. A dynamically typed VM would need either a form
for every pair of operand representations or a tag test in each; here one form per operation and type
suffices. Division and remainder by a constant use the \texttt{\_K} form only when the constant is
positive, so these instructions contain no division-by-zero or overflow check. An integer literal in
floating-point arithmetic is converted at compile time, and literals from $-2^{15}$ to $2^{15}-1$ are held
in the instruction itself rather than in the constant pool.

\subsection{T1: compare and jump}\label{sec:design-compare}
A condition such as \texttt{while i < n} compiles to a single \texttt{JUMP\_IF\_NOT\_\allowbreak{}LT\_INT} instead of
a comparison that pushes a boolean followed by a jump that pops it. Combined forms compare a local with a
literal (\texttt{JUMP\_IF\_NOT\_EQ\_INT\_K} in \cref{fig:account}). A condition \texttt{a and b} compiles
to one jump per operand and never materialises a boolean.

\subsection{T1: in-place variable updates}\label{sec:design-inplace}
\texttt{n += 1} on an \texttt{int} local compiles to \texttt{LOCAL\_ADD\_INT\_K}, which updates the slot
directly instead of loading it, pushing the constant, adding and storing, and similar forms exist for
module-level variables. A variable captured by a closure lives in a heap cell rather than a slot and keeps
the generic sequence; the compiler knows which variables are captured before it emits code.

\subsection{T3: uniqueness-directed string building}\label{sec:design-append}
Strings are immutable values, so \texttt{s += line} in a loop copies \texttt{s} each time, which is
quadratic. The compiler emits \texttt{APPEND\_LOCAL} (or \texttt{APPEND\_GLOBAL}) for \texttt{s += t} and
\texttt{s = s + t} on a \texttt{str} variable. At run time the instruction tests \cref{eq:unique}: if the
string is unique it grows its buffer in place, by half again when full, so $n$ appends cost $O(n)$
amortised; otherwise it builds a new string, so no other holder sees a change. The static type selects
the instruction; the count decides, per execution, whether copy-on-write must copy. For a module-level
variable the compiler also requires that computing \texttt{t} makes no call, since a call could read or
change the variable before the append.

\subsection{T2: fixed-offset fields}\label{sec:design-fields}
An object stores its fields in one array, the parent tree's fields first, so a field has the same
position in a tree and in every tree that extends it, and \texttt{obj.x} is an indexed load. The
specialisation concerns the receiver. When the object is in a plain local slot (\texttt{self}, a
parameter, or a local that no closure captures), \texttt{GET\_FIELD\_L} and \texttt{SET\_FIELD\_L} name
the slot and the field. Nothing is pushed, so the object's count is not touched: the slot already holds
a reference for the whole instruction. Compound assignment to an \texttt{int} or \texttt{float} field
becomes one instruction such as \texttt{FIELD\_ADD\_INT\_L}, which replaces five (\cref{fig:account}).
Optional chaining (\texttt{?.}) and weak fields keep the generic forms because they must test the
receiver.

\subsection{T2: direct method calls}\label{sec:design-calls}
Each method name has a number, and each tree has a table from method numbers to functions: its own
methods, then inherited ones, then its traits' defaults. A virtual call, \texttt{INVOKE}, indexes the
table of the receiver's tree, so even dynamic dispatch costs one array index and no inline cache is
needed. When the compiler can prove which function will run it emits \texttt{CALL\_METHOD}~$n$, which
calls method function $n$ without consulting a table. The proof is a whole-program fact: the receiver's
static type is a tree $C$, and
\begin{equation}
  \forall D \preceq C:\; \mathit{impl}_D(m) = \mathit{impl}_C(m),
  \label{eq:direct}
\end{equation}
that is, no tree anywhere in the program that extends $C$ overrides $m$. \texttt{super} and
\texttt{init} calls are always direct. A receiver typed by a trait keeps \texttt{INVOKE}, as does code
entered at the REPL, where a later entry may add an overriding tree and so falsify \cref{eq:direct}.

\subsection{T4: cheaper calls}\label{sec:design-frames}
Profiling the baseline on a recursive benchmark showed that the cost of a call was the number of
instructions executed, not stalls: branch mispredictions were about 0.1\%. Four changes remove work.
\emph{Leaner frames:} a frame no longer stores a closure pointer, since a closure's captured variables
are reached through the function value that a closure call leaves under slot~0, and the frame base is
32 bits. Arguments stay where the caller pushed them and become slots $0..n$, as the receiver does for
methods. \emph{Known callees:} a call to a module-level function compiles to \texttt{CALL\_GLOBAL}, and
a self-call to \texttt{CALL\_SELF}; neither pushes the function or tests that it is set, which is safe
because such functions cannot be reassigned. The rare checks (step limit, recursion limit, a new stack
segment) share one branch. \emph{One return path:} a return drops the frame's references inline while
other holders remain, calling into the runtime only when an object may be freed. \emph{Self tail
calls:} \texttt{return f(..)} inside \texttt{f}, outside any \texttt{try}, reuses the frame; it still
counts as a step, and a stack trace reports the frame once with the number of elided calls. Finally, a
function whose body is one expression that cannot fail is compiled in place of its calls. Integer
\texttt{+}, \texttt{-} and \texttt{*} can overflow, so functions using them are never inlined, because
an error inside them must show their frame.

\begin{figure*}[t]
\centering
\begin{minipage}[t]{0.27\textwidth}
\textbf{\scriptsize (a) Source}
\begin{lstlisting}[language=plum, basicstyle=\scriptsize\ttfamily, linerange={1-15}]
tree Account {
    balance: int
    branch deposit(amount: int) {
        self.balance += amount
    }
}

branch total(n: int) -> int {
    plant acc = Account(0)
    for i in 0..n {
        if i % 3 == 0 {
            acc.deposit(i)
        }
    }
    return acc.balance
\end{lstlisting}
\end{minipage}\hfill
\begin{minipage}[t]{0.34\textwidth}
\textbf{\scriptsize (b) Baseline 2.1.4}
\begin{lstlisting}[basicstyle=\scriptsize\ttfamily, breaklines=true, breakatwhitespace=true, breakindent=0pt, linerange={11-34}]
== total (1 parameter, 4 slots) ==
0000    9  CONST 0  ; 0
0003    |  NEW_OBJECT 1 1
0008    |  SET_LOCAL 1
0011   10  CONST 0  ; 0
0014    |  SET_LOCAL 2
0017    |  GET_LOCAL 0
0020    |  SET_LOCAL 3
0023    |  FOR_RANGE 2 0 33  ; local 2 < local 3, else -> 0063
0030   11  GET_LOCAL 2
0033    |  CONST 2  ; 3
0036    |  MOD_INT
0037    |  CONST 0  ; 0
0040    |  EQ_INT
0041    |  JUMP_IF_FALSE 12  ; -> 0056
0044   12  GET_LOCAL 1
0047    |  GET_LOCAL 2
0050    |  INVOKE 0 1
0055    |  POP
0056   10  FOR_NEXT 2 0 40  ; -> 0023
0063   15  GET_LOCAL 1
0066    |  GET_FIELD 0
0069    |  RETURN
0070    8  RETURN_NONE
\end{lstlisting}
\end{minipage}\hfill
\begin{minipage}[t]{0.34\textwidth}
\textbf{\scriptsize (c) With specialisation}
\begin{lstlisting}[basicstyle=\scriptsize\ttfamily, breaklines=true, breakatwhitespace=true, breakindent=0pt, linerange={11-37}]
== total (1 parameter, 4 slots) ==
0000    9  CONST 0  ; 0
0003    |  NEW_OBJECT 1 1
0008    |  SET_LOCAL 1
0011   10  CONST 0  ; 0
0014    |  SET_LOCAL 2
0017    |  GET_LOCAL 0
0020    |  SET_LOCAL 3
0023    |  FOR_RANGE 2 0 29  ; local 2 < local 3, else -> 0059
0030   11  MOD_INT_LK 2 2  ; 3
0035    |  JUMP_IF_NOT_EQ_INT_K 0 12  ; 0, else -> 0052
0040   12  GET_LOCAL 1
0043    |  GET_LOCAL 2
0046    |  CALL_METHOD 0 1
0051    |  POP
0052   10  FOR_NEXT 2 0 29  ; -> 0030
0059   15  GET_FIELD_L 1 0
0064    |  RETURN
0065    8  RETURN_NONE

== Account.deposit (2 parameters, 2 slots) ==
0000    4  FIELD_ADD_INT_L 0 0 1
0007    3  RETURN_NONE
\end{lstlisting}
\end{minipage}
\caption{One function under the baseline (b) and with the specialisations of \cref{sec:design} (c), as
printed by \texttt{plum dis}. Per loop iteration, the path that skips the call executes 7 instructions in
(b) and 3 in (c); the path that calls executes 11 and 7. The method body becomes a single
\texttt{FIELD\_ADD\_INT\_L} (\cref{sec:design-fields}) and the call a \texttt{CALL\_METHOD}
(\cref{sec:design-calls}).}
\label{fig:account}
\end{figure*}

\subsection{T3: moves on last use and borrowed reads}\label{sec:design-moves}
Profiling the remaining overhead showed two sources of count updates. In a collection-heavy benchmark,
12\% of all executed instructions pushed a local list only to index it: \texttt{xs[i]} loaded the
list (one increment), loaded the index, indexed, and released the list (one call to decrement). The
slot already holds a reference for the duration of the instruction, so \texttt{INDEX\_LIST\_L},
\texttt{INDEX\_LIST\_LL} and \texttt{LEN\_L} read the list, string or map where it lies and count
nothing: a \emph{borrowed read}, the same fact that licenses \texttt{GET\_FIELD\_L}
(\cref{sec:design-fields}). The second source is copies that are never used again. A liveness analysis
over each function's bytecode finds the last read of every local, and the compiler turns it into
\texttt{MOVE\_LOCAL}, which transfers the slot's reference instead of adding one, so a list passed on
its last use is updated in place by the callee rather than copied (\cref{eq:unique} then holds). The
analysis is conservative: a \texttt{try} handler counts as reachable from every instruction it covers,
creating a closure counts as reading every slot, and captured variables are never moved. It moves only
strings and collections of plain data: moving an object could free it earlier, which a program can
observe through weak references or files closing. Finally, interpolation writes integer, boolean and
string parts straight into the result (\texttt{BUILD\_TEXT}) instead of building a temporary string for
each, which removes allocations rather than counts.

\subsection{T1: superinstructions}\label{sec:design-super}
With the specialisations above in place, we counted every executed pair of instructions over the
benchmark suite (780\,M instructions) to find what dispatch remained, the classic route to
superinstructions \cite{proebsting1995,casey2007}. The four pairs we fused each
remove a dispatch and a stack transfer: a remainder test against zero followed by its branch
(\texttt{if x \% k == 0}, 7.1\% of all executed instructions), \texttt{s += v} with \texttt{v} computed
on the stack, arithmetic between two locals (\texttt{ADD\_INT\_LL} and its siblings), and a \texttt{while}
loop over an integer local whose test is repeated at the bottom of the body
(\texttt{LOOP\_IF\_LT\_INT\_LK}), so that each iteration ends in one conditional branch instead of a
jump followed by the test. Each was measured on its own against the build without it and kept only for
a gain (\cref{tab:rejected}).

Measuring them exposed a larger effect that is not a specialisation at all. GCC~15 compiled the end of
every compare-and-jump, \texttt{if (!holds) ip += d}, into a conditional move. The address of the next
instruction then depends on the comparison, and in a loop whose comparison waits for a division the
processor cannot run ahead: 45 cycles per iteration. GCC~13 emitted a branch, which the processor
predicts. An empty \texttt{asm volatile("")} on the taken path keeps it a branch with both compilers.
This is the indirect cost $\delta_s$ of \cref{eq:delta} in its purest form: the instruction count was
unchanged, and its removal made the affected benchmark 2.3 times faster (\cref{sec:eval-rq2}).

\subsection{T4: value representation, a negative result}\label{sec:design-nanbox}
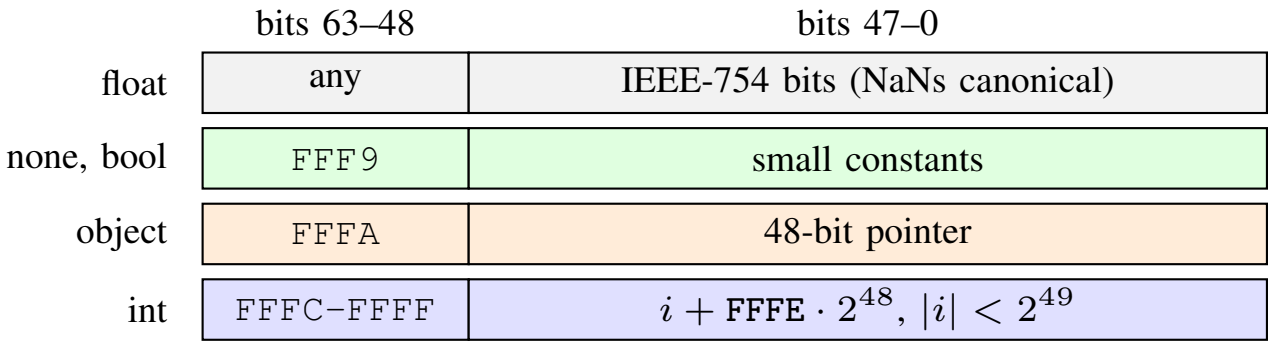
\begin{figure}[t]
\centering
\begin{tikzpicture}[font=\scriptsize, x=0.11cm, y=0.5cm]
\node[anchor=east] at (-1,0) {float};
\draw[fill=black!5] (0,0-0.4) rectangle (16,0+0.4) node[midway] {any};
\draw[fill=black!5] (16,0-0.4) rectangle (64,0+0.4) node[midway] {IEEE-754 bits (NaNs canonical)};
\node[anchor=east] at (-1,-1) {none, bool};
\draw[fill=green!12] (0,-1-0.4) rectangle (16,-1+0.4) node[midway] {\texttt{FFF9}};
\draw[fill=green!12] (16,-1-0.4) rectangle (64,-1+0.4) node[midway] {small constants};
\node[anchor=east] at (-1,-2) {object};
\draw[fill=orange!15] (0,-2-0.4) rectangle (16,-2+0.4) node[midway] {\texttt{FFFA}};
\draw[fill=orange!15] (16,-2-0.4) rectangle (64,-2+0.4) node[midway] {48-bit pointer};
\node[anchor=east] at (-1,-3) {int};
\draw[fill=blue!12] (0,-3-0.4) rectangle (16,-3+0.4) node[midway] {\texttt{FFFC--FFFF}};
\draw[fill=blue!12] (16,-3-0.4) rectangle (64,-3+0.4) node[midway] {$i + \mathtt{FFFE}\cdot 2^{48}$, $|i|<2^{49}$};
\node at (8,0.8) {bits 63--48}; \node at (40,0.8) {bits 47--0};
\end{tikzpicture}
\caption{The 8-byte NaN-boxed layout (\cref{eq:nanbox}). Integers outside $\pm 2^{49}$ are boxed as heap
objects.}
\label{fig:nanbox}
\end{figure}

Halving values from 16 to 8 bytes by NaN boxing is the usual next step in a dynamic VM. We implemented it
as a build option sharing one source with the 16-byte layout through accessor functions
(\cref{fig:nanbox}). A float is stored as its own bits. \texttt{none}, booleans and 48-bit object
pointers occupy tagged negative quiet NaNs, and an integer $i$ with $|i| < 2^{49}$ is stored inline as
\begin{equation}
  \mathit{bits}(i) \;=\; i + \mathtt{0xFFFE\,0000\,0000\,0000} \pmod{2^{64}},
  \label{eq:nanbox}
\end{equation}
which places it in the range \texttt{0xFFFC}\dots\texttt{0xFFFF} of the top 16 bits. Any other integer is
boxed on the heap, so \texttt{int} keeps its 64-bit semantics and its overflow errors. NaNs produced by
the hardware or by parsing are canonicalised so that no payload can be read as a tag. Integer
instructions take an inline fast path when operands and result are inline, and leave boxing and overflow
to out-of-line helpers, which keeps the interpreter loop at 39\,KB instead of 50\,KB. \Cref{eq:delta}
explains the outcome measured in \cref{sec:eval-nanbox}: the typed instruction stream had already removed
the tag tests that NaN boxing makes cheaper, while every integer result now needs a range test, so the
saving in $c_m$ is offset by new work and by $\delta_s$.

\subsection{Measured and not adopted}\label{sec:design-rejected}
\Cref{tab:rejected} lists the changes we built, measured and did not keep. Two deserve comment. Keeping
the VM's stack pointer in a register across instructions, the usual remedy for the store and reload that
every stack instruction performs, required splitting the interpreter loop so the hot instructions could
keep it in a local; the extra dispatch and register pressure made it 9.7\% slower with GCC~15 and 1.9\%
with GCC~13, and the dependency it was meant to break turned out to be the conditional move above.
A register-based encoding was prototyped for arithmetic on locals: 23 three-address instructions and a
compiler rule that computes \texttt{x = e} directly into \texttt{x}'s slot. It removed 11.7\% and 20.5\%
of the dispatched instructions on the two arithmetic benchmarks and 10.5\% and 19.6\% of their cycles,
4 to 6 cycles per dispatch removed, and nothing elsewhere. Extrapolating from the share of pure
data-movement instructions that remain, a full register VM would gain 3--11\% on the suite for a
rewrite of roughly 4{,}000 lines of the compiler; we leave register-form arithmetic for a future
re-encoding of the instruction set rather than a separate VM.

\begin{table}[t]
\centering
\caption{Changes measured and not adopted (GCC~15 unless noted)}
\label{tab:rejected}
\scriptsize
\begin{tabular}{@{}p{3.1cm} p{4.6cm}@{}}
\toprule
Change & Measured effect \\
\midrule
Threaded dispatch (computed goto) & one benchmark $+3.5$\%, another $-20$\% \\
Per-call-site inline caches & not needed: method tables index in one step \\
Bottom-tested \texttt{FOR\_EACH} & $+8.6$\% instructions in the whole loop (register allocation) \\
Fused \texttt{for-each} back-edge & within noise ($-1.8$\%, $+1.3$\%) \\
Stack pointer in a register & $+9.7$\% cycles (GCC~15), $+1.9$\% (GCC~13) \\
Register VM (prototype) & $-10.5$\% and $-19.6$\% cycles on two benchmarks; est.\ 3--11\% overall \\
8-byte NaN-boxed values & no faster on the geometric mean; memory up to $-40$\% (\cref{sec:eval-nanbox}) \\
Moving objects on last use & changes observable lifetimes (weak references, files) \\
\bottomrule
\end{tabular}
\end{table}

\subsection{Preserving behaviour}\label{sec:design-correct}
Equivalence (rule 1) is enforced by tests rather than assumed. Every specialisation ships with golden
tests whose expected output, including error messages, line numbers and stack traces, was produced by
the unspecialised compiler and is compared byte for byte; for the call changes, every trace not meant to
change was compared against the previous binary. A test checks that every instruction the compiler can
emit has a case in the VM and is documented. The NaN-boxed layout runs the full test suite, a dedicated
test of every integer instruction across the $\pm 2^{49}$ boundary, and sanitizer builds in continuous
integration. In the evaluation (\cref{sec:eval}), every configuration must print exactly the output of
the baseline on every benchmark before it is timed.

\section{Evaluation}\label{sec:eval}

We evaluate the specialisations against five research questions.
\begin{description}
  \item[RQ1] How much does each class of specialisation contribute, and how do the contributions add up?
  \item[RQ2] Do the gains come from the terms of \cref{eq:cost} that the model predicts?
  \item[RQ3] Where does the specialised interpreter stand against other implementations of dynamic and
    typed languages?
  \item[RQ4] Does NaN boxing still pay once the instruction stream is typed?
  \item[RQ5] How reliable are the measurements?
\end{description}

\subsection{Experimental setup}\label{sec:eval-setup}
\Cref{tab:env} lists the environment. We built one binary per stage of the work, each from the commit
that completed that stage, all with the same compiler and the same default flags (\texttt{-O2}, no
link-time or profile-guided optimisation), so that the binaries differ only in the specialisations they
contain. Stage \emph{T1} is release 2.2.0, which introduced operand forms, compare-and-jump and in-place
variable updates; \emph{+T3} adds in-place string append; \emph{+T2} adds fixed-offset field access and
direct method calls; \emph{+T4} adds the call changes; \emph{+RC} adds borrowed reads and moves on last
use (and the interpreter-loop alignment of \cref{sec:eval-threats}); and \emph{+SI}, the final stage, is
release 2.3.0 with the superinstructions and the branch fix of \cref{sec:design-super}. An eighth binary
is release 2.3.0 built with NaN-boxed values.

The eleven benchmarks of the \plum repository \cite{plumlang} cover arithmetic loops (\texttt{loop},
\texttt{collatz}, \texttt{mandelbrot}), calls (\texttt{fib}), objects and methods (\texttt{cart},
\texttt{dispatch}), collections passed to functions and indexed (\texttt{lists}), text (\texttt{strings}, \texttt{textbuild}, \texttt{words}) and a JSON workload
(\texttt{jsondoc}). Each has a Python and a JavaScript twin implementing the same algorithm. Before any
timing, every configuration and twin ran every benchmark once, and its output had to equal the
baseline's byte for byte; all 121 combinations (eight builds and three other runtimes) passed.

\begin{table}[t]
\centering
\caption{Experimental environment}
\label{tab:env}
\scriptsize
\begin{tabular}{@{}l p{5.2cm}@{}}
\toprule
CPU & Intel Core i5-13450HX (6 P-cores, 4 E-cores); runs pinned to one P-core \\
OS & Linux 7.0, x86-64 \\
Compiler & GCC 15.2, \texttt{-O2 -DNDEBUG} for every \plum binary \\
\plum & 2.1.4 (base) to 2.3.0 (final); 16-byte and 8-byte values \\
Others & CPython 3.14.4; Node.js 24.21 with and without \texttt{--jitless} \\
Runs & \ncountRounds{} runs per benchmark and configuration under \texttt{perf stat} (cycles, instructions), interleaved in random order; \nrounds{} plain runs for wall-clock time and peak memory \\
\bottomrule
\end{tabular}
\end{table}

\subsection{Statistical method}\label{sec:eval-method}
Following Georges et al.\ \cite{georges2007} and Kalibera and Jones \cite{kalibera2013}, we treat every
process invocation as one sample and report medians, not best-of-$n$. In each round, the
configurations run in a fresh random order for every benchmark, so slow drift of the machine spreads
across all of them. The cost $T$ of a run is the number of core cycles it takes, read from the hardware
counters with \texttt{perf stat}. The measurement machine is a laptop whose clock frequency cannot be
fixed without administrator rights, and in a first run wall-clock times varied by up to a third between
identical runs; cycles do not depend on the clock frequency and are far less disturbed by other
programs, so we use them throughout and keep wall-clock time and peak memory from a separate set of
plain runs. The speedup of configuration $c$ over the baseline on benchmark $b$ is the ratio of
medians
\begin{equation}
  S_b(c) \;=\; \frac{\operatorname{med}\, T_b(\mathrm{base})}{\operatorname{med}\, T_b(c)},
  \label{eq:speedup}
\end{equation}
and the overall speedup is the geometric mean over the set $\mathcal{B}$ of benchmarks,
\begin{equation}
  \bar{S}(c) \;=\; \Big(\prod_{b\in\mathcal{B}} S_b(c)\Big)^{1/|\mathcal{B}|}.
  \label{eq:geomean}
\end{equation}
Confidence intervals are 95\% percentile bootstrap intervals: we resample each configuration's runs with
replacement 2{,}000 times, recompute \cref{eq:speedup} (and \cref{eq:geomean} from the same resamples),
and take the 2.5th and 97.5th percentiles. Hardware counters give the retired instructions $I$ and
cycles $C$ of each run, from which
\begin{equation}
  \mathrm{IPC} \;=\; I / C .
  \label{eq:ipc}
\end{equation}
Instruction counts are almost independent of machine noise, so they measure the first three terms of
\cref{eq:cost} directly, while cycles also include the indirect cost $\delta_s$ of
\cref{eq:delta}. \plum has no JIT and therefore no warm-up \cite{barrett2017}; each sample is a complete
run, including start-up and compilation.

\subsection{RQ1: contribution of each class}\label{sec:eval-rq1}
\begin{figure}[t]
\centering
\begin{tikzpicture}
\begin{axis}[
  width=\columnwidth, height=4.4cm, ybar, bar width=12pt, ymin=0, ymax=3.3,
  ylabel={geometric-mean speedup}, ylabel style={font=\scriptsize},
  xtick=data, xticklabels from table={data/stages.dat}{label},
  tick label style={font=\scriptsize}, ymajorgrids, grid style={black!10},
  nodes near coords, nodes near coords style={font=\tiny, above=3pt},
  every node near coord/.append style={/pgf/number format/fixed, /pgf/number format/precision=2}]
\addplot[fill=blue!35, draw=blue!60!black,
  error bars/.cd, y dir=both, y explicit, error bar style={black}]
  table[x=stage, y=speedup,
        y error plus expr=\thisrow{hi}-\thisrow{speedup},
        y error minus expr=\thisrow{speedup}-\thisrow{lo}] {data/stages.dat};
\end{axis}
\end{tikzpicture}
\caption{Geometric-mean speedup over the eleven benchmarks after each stage (\cref{eq:geomean}), with 95\%
bootstrap confidence intervals.}
\label{fig:stages}
\end{figure}
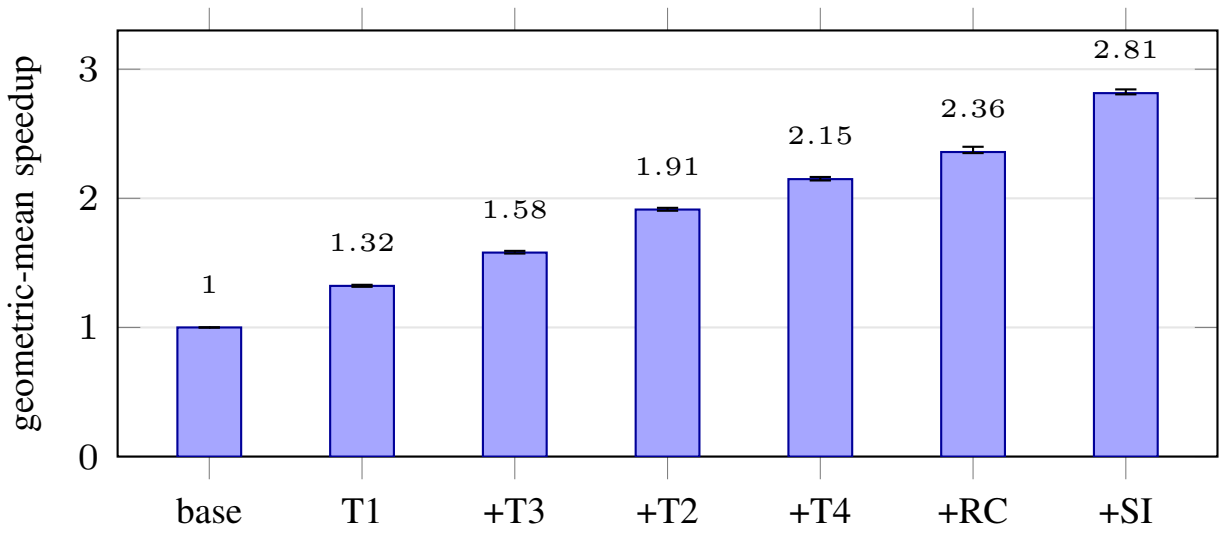

\Cref{tab:speedup} gives the speedup of every stage over the baseline, cumulatively, and
\cref{fig:stages} shows the geometric means with their confidence intervals. Each class adds a
distinct, statistically clear step. T1 alone, operands from the instruction, compare-and-jump and in-place
variable updates, makes the VM \ngeoOperands$\times$ faster. The in-place append of T3 raises this to
\ngeoAppend$\times$, almost entirely through one benchmark: \texttt{textbuild}, which builds a large string
line by line, goes from quadratic to linear behaviour and reaches \nsTextbuildAppend$\times$ in a single
step. T2 brings the mean to \ngeoFields$\times$, again concentrated where it applies: \texttt{dispatch} and
\texttt{cart}, whose inner loops call methods and update fields, move from \nsDispatchAppend$\times$ to
\nsDispatchFields$\times$ and from \nsCartAppend$\times$ to \nsCartFields$\times$. T4 lifts the
call-bound \texttt{fib} from \nsFibFields$\times$ to \nsFibCalls$\times$ and the mean to
\ngeoCalls$\times$. Borrowed reads and moves (+RC) take the mean to \ngeoRefcounts$\times$, through the
two benchmarks that pass collections and build text: \texttt{lists} from \nsListsCalls$\times$ to
\nsListsRefcounts$\times$ and \texttt{strings} from \nsStringsCalls$\times$ to \nsStringsRefcounts$\times$.
The superinstructions and the branch fix (+SI) finish at \ngeoFinal$\times$ (95\% CI
\ngeoFinalLo--\ngeoFinalHi), with the arithmetic loops gaining most: \texttt{loop} from
\nsLoopRefcounts$\times$ to \nsLoopFinal$\times$, \texttt{collatz} from \nsCollatzRefcounts$\times$ to
\nsCollatzFinal$\times$. The largest final speedup is \nmaxFinal$\times$ on \texttt{\nmaxFinalBench}.

The specialisations are largely independent: each benchmark gains at the stage whose licensing fact
matches its hot path, and later stages rarely undo earlier gains. Two benchmarks gain little at any
stage: \texttt{jsondoc} (\nsJsondocFinal$\times$) and \texttt{words} (\nsWordsFinal$\times$) spend their
time in the runtime library, parsing, hashing and splitting text, which is the term $W$ of
\cref{eq:cost} that no instruction-level specialisation touches.

\begin{table}[t]
\centering
\caption{Speedup over the baseline after each stage (cumulative, ratio of medians, \cref{eq:speedup})}
\label{tab:speedup}
\scriptsize
\setlength{\tabcolsep}{3.2pt}
\begin{tabular}{@{}l r rrrrrr c@{}}
\toprule
& base & \multicolumn{6}{c}{speedup over base (cumulative)} & 95\% CI \\
\cmidrule(lr){3-8}
Benchmark & (Gcyc) & T1 & +T3 & +T2 & +T4 & +RC & +SI & (final) \\
\midrule
\texttt{cart} & 1.82 & 1.28 & 1.27 & 2.72 & 3.21 & 3.28 & 3.25 & [3.24, 3.36] \\
\texttt{collatz} & 5.94 & 2.24 & 2.23 & 2.26 & 2.85 & 2.93 & 4.37 & [4.36, 4.41] \\
\texttt{dispatch} & 1.41 & 1.16 & 1.13 & 3.53 & 3.57 & 3.59 & 3.63 & [3.62, 3.64] \\
\texttt{fib} & 0.29 & 1.31 & 1.30 & 1.47 & 3.36 & 3.29 & 3.39 & [3.36, 3.45] \\
\texttt{jsondoc} & 1.11 & 1.06 & 0.99 & 0.98 & 1.00 & 1.07 & 1.07 & [1.02, 1.14] \\
\texttt{lists} & 1.95 & 1.44 & 1.44 & 1.56 & 1.50 & 2.16 & 2.71 & [2.69, 2.84] \\
\texttt{loop} & 1.24 & 1.37 & 1.37 & 1.33 & 1.35 & 1.36 & 3.92 & [3.91, 3.93] \\
\texttt{mandelbrot} & 1.54 & 2.11 & 2.11 & 2.18 & 2.41 & 2.39 & 3.04 & [3.04, 3.05] \\
\texttt{strings} & 0.68 & 1.04 & 1.06 & 1.05 & 1.03 & 1.76 & 1.76 & [1.75, 1.77] \\
\texttt{textbuild} & 1.47 & 1.00 & 7.21 & 7.11 & 7.23 & 7.11 & 7.09 & [7.06, 7.13] \\
\texttt{words} & 1.37 & 1.08 & 1.16 & 1.18 & 1.13 & 1.18 & 1.16 & [1.15, 1.19] \\
\midrule
geo.\ mean & & \textbf{1.32} & \textbf{1.58} & \textbf{1.91} & \textbf{2.15} & \textbf{2.36} & \textbf{2.81} & [2.81, 2.84] \\
\bottomrule
\end{tabular}

\end{table}

\subsection{RQ2: where the time goes}\label{sec:eval-rq2}
\Cref{tab:counts} compares retired instructions, cycles and IPC (\cref{eq:ipc}) between the baseline and
the final VM. Over all benchmarks the final VM executes \ngeoInstrRatio$\times$ fewer instructions, close
to its \ngeoFinal$\times$ speedup, and its IPC rises only modestly (\nipcBase{} to \nipcFinal{},
geometric means). Most of the gain is therefore the removal of instructions, the terms $N c_d$, $M c_m$
and $R c_r$ of \cref{eq:cost}, rather than better use of the processor.

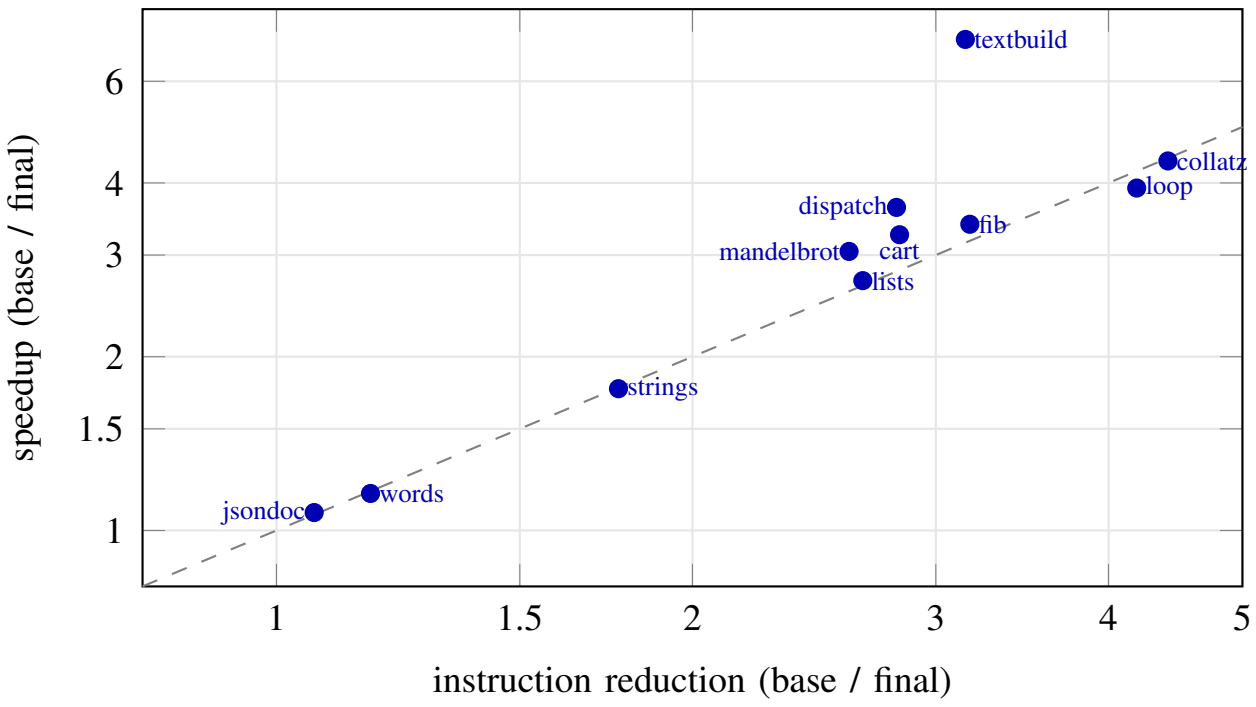
\begin{figure}[t]
\centering
\begin{tikzpicture}
\begin{axis}[
  width=\columnwidth, height=5.4cm, xmin=0.8, xmax=5, ymin=0.8, ymax=8, ymode=log, xmode=log,
  log basis x=2, log basis y=2,
  xtick={1,1.5,2,3,4,5}, xticklabels={1,1.5,2,3,4,5},
  ytick={1,1.5,2,3,4,6}, yticklabels={1,1.5,2,3,4,6},
  xlabel={instruction reduction (base / final)}, ylabel={speedup (base / final)},
  label style={font=\scriptsize}, tick label style={font=\scriptsize}, grid=major, grid style={black!10}]
\addplot[domain=0.8:5, samples=2, dashed, black!50] {x};
\addplot[only marks, mark=*, mark size=1.6pt, blue!70!black,
  nodes near coords, point meta=explicit symbolic,
  visualization depends on={value \thisrow{side} \as \labelside},
  every node near coord/.append style={font=\tiny, anchor=\labelside, inner sep=1.5pt}]
  table[x=iratio, y=speedup, meta=bench] {data/scatter.dat};
\end{axis}
\end{tikzpicture}
\caption{Speedup against reduction in retired instructions (log scales). On the dashed diagonal, time
falls exactly with instruction count. \texttt{textbuild} gains extra from removed memory traffic.}
\label{fig:scatter}
\end{figure}

\Cref{fig:scatter} makes the relation visible: each benchmark's speedup against its reduction in
instructions. Points on the diagonal gained exactly what the instruction count predicts. Most lie on or
near it, and \texttt{textbuild} lies far above: removing the quadratic copy also removed memory
traffic, which instruction counts do not see.

The most instructive point is one that is no longer an outlier. Before the final stage, \texttt{loop}
executed \nloopIratioPre$\times$ fewer instructions than the baseline but ran only
\nloopSpeedupPre$\times$ faster, because its IPC fell from \nloopIpcBase{} to \nloopIpcPre. Our first
explanation was the obvious one for a stack machine: every instruction stores and reloads the stack
pointer through memory, which forms a dependency chain. Keeping the stack pointer in a register made
the VM slower (\cref{tab:rejected}), so the explanation was wrong. A hardware profile showed the actual
chain: GCC~15 had compiled the end of every compare-and-jump into a conditional move, so the address of
the next instruction waited for a comparison that itself waited for a division
(\cref{sec:design-super}). Keeping that code a branch, together with the two superinstructions this loop
uses, takes \texttt{loop} to \nloopIratioFinal$\times$ fewer instructions and \nloopSpeedupFinal$\times$
faster at an IPC of \nloopIpcFinal{}; the final stage alone made it \nloopFixGain$\times$ faster. This is
the indirect cost $\delta_s$ of \cref{eq:delta} at its largest: a code-generation decision of the C
compiler, invisible in the instruction count, outweighed every specialisation applied to that loop.

\begin{table}[t]
\centering
\caption{Retired instructions, cycles and IPC, baseline against final (medians of \ncountRounds{} runs)}
\label{tab:counts}
\scriptsize
\setlength{\tabcolsep}{3.4pt}
\begin{tabular}{@{}l rrr rr rr@{}}
\toprule
& \multicolumn{3}{c}{instructions ($10^9$)} & \multicolumn{2}{c}{cycles ($10^9$)} & \multicolumn{2}{c}{IPC} \\
\cmidrule(lr){2-4}\cmidrule(lr){5-6}\cmidrule(l){7-8}
Benchmark & base & final & ratio & base & final & base & final \\
\midrule
\texttt{cart} & 7.50 & 2.65 & 2.82 & 1.82 & 0.56 & 4.12 & 4.74 \\
\texttt{collatz} & 21.28 & 4.82 & 4.42 & 5.94 & 1.36 & 3.58 & 3.54 \\
\texttt{dispatch} & 5.40 & 1.92 & 2.81 & 1.41 & 0.39 & 3.83 & 4.95 \\
\texttt{fib} & 1.35 & 0.42 & 3.17 & 0.29 & 0.09 & 4.59 & 4.90 \\
\texttt{jsondoc} & 4.01 & 3.77 & 1.06 & 1.11 & 1.04 & 3.60 & 3.63 \\
\texttt{lists} & 8.94 & 3.37 & 2.66 & 1.95 & 0.72 & 4.59 & 4.68 \\
\texttt{loop} & 5.52 & 1.32 & 4.19 & 1.24 & 0.32 & 4.43 & 4.15 \\
\texttt{mandelbrot} & 6.79 & 2.61 & 2.60 & 1.54 & 0.51 & 4.41 & 5.17 \\
\texttt{strings} & 2.77 & 1.57 & 1.77 & 0.68 & 0.39 & 4.07 & 4.05 \\
\texttt{textbuild} & 2.29 & 0.73 & 3.15 & 1.47 & 0.21 & 1.56 & 3.51 \\
\texttt{words} & 4.60 & 3.93 & 1.17 & 1.37 & 1.18 & 3.37 & 3.34 \\
\bottomrule
\end{tabular}

\end{table}

\subsection{RQ3: comparison with other implementations}\label{sec:eval-rq3}
\Cref{tab:versus} relates the final VM to CPython~3.14 and to Node.js~24 with and without its JIT. The
baseline was already \ngeoBaseVsPy$\times$ faster than CPython; after specialisation \plum is
\ngeoVsPy$\times$ faster (95\% CI \ngeoVsPyLo--\ngeoVsPyHi), from \nminVsPy$\times$ on
\texttt{\nminVsPyBench} to \nmaxVsPy$\times$ on \texttt{\nmaxVsPyBench}. Against Node.js with its JIT
disabled, which is the fairest comparison between interpreters, it moves from \ngeoBaseVsNodeJitless$\times$
(slower) to \ngeoVsNodeJitless$\times$ (faster). V8's optimising JIT remains ahead overall
(\ngeoVsNode$\times$), as expected of a compiler to machine code; \plum is faster than the JIT on
\texttt{fib}, \texttt{textbuild} and \texttt{words}, where start-up, calls or library work dominate. Cycles count every thread of a process, so Node.js's figures include its JIT compiler threads. These
comparisons are between implementations rather than languages: CPython and V8 execute dynamically typed
code and do work that \plum's checker has done in advance.

\begin{table}[t]
\centering
\caption{Final \plum against other implementations (speedup, ratio of medians; $>1$ means \plum is faster)}
\label{tab:versus}
\scriptsize
\begin{tabular}{@{}l r rrr@{}}
\toprule
& \plum & \multicolumn{3}{c}{\plum speedup over} \\
\cmidrule(l){3-5}
Benchmark & (Gcyc) & CPython & Node (no JIT) & Node (JIT) \\
\midrule
\texttt{cart} & 0.56 & 4.11 & 2.68 & 0.32 \\
\texttt{collatz} & 1.36 & 7.91 & 2.13 & 0.82 \\
\texttt{dispatch} & 0.39 & 3.41 & 3.32 & 0.37 \\
\texttt{fib} & 0.09 & 3.08 & 3.53 & 1.32 \\
\texttt{jsondoc} & 1.04 & 1.03 & 0.62 & 0.60 \\
\texttt{lists} & 0.72 & 3.09 & 3.33 & 0.70 \\
\texttt{loop} & 0.32 & 10.52 & 4.25 & 0.68 \\
\texttt{mandelbrot} & 0.51 & 8.14 & 2.63 & 0.32 \\
\texttt{strings} & 0.39 & 1.94 & 1.03 & 0.54 \\
\texttt{textbuild} & 0.21 & 6.62 & 1.42 & 1.27 \\
\texttt{words} & 1.18 & 1.22 & 1.50 & 1.07 \\
\midrule
geo.\ mean & & \textbf{3.63} & \textbf{2.09} & \textbf{0.65} \\
\bottomrule
\end{tabular}

\end{table}

\subsection{RQ4: NaN boxing}\label{sec:eval-nanbox}
\Cref{tab:nanbox} compares the NaN-boxed build with the 16-byte final VM. On the geometric mean the two
take the same number of cycles (\nnanTime\%), although the NaN-boxed build executes more instructions
(\nnanInstr\%). The effect splits by kind of work. Integer code pays: every integer result must be
range-checked against \cref{eq:nanbox}, so \texttt{collatz} pays the most (instructions \nnanInsCollatz\%,
cycles \nnanCycCollatz\%), followed by \texttt{cart} (cycles \nnanCycCart\%). Float code needs no tag at all,
so \texttt{mandelbrot} executes fewer instructions (\nnanInsMandelbrot\%), yet its cycles barely move
(\nnanCycMandelbrot\%), which we attribute to the larger interpreter loop and its 10-byte 64-bit constants:
the $\delta_s$ term again. Programs that move many values gain from the smaller footprint
(cycles: \texttt{textbuild} \nnanCycTextbuild\%, \texttt{dispatch} \nnanCycDispatch\%, \texttt{words}
\nnanCycWords\%). The clear gain is memory. Benchmarks that hold large data shrink (peak memory: \texttt{textbuild} \nnanMemTextbuild\%,
\texttt{jsondoc} \nnanMemJsondoc\%, \texttt{words} \nnanMemWords\%), and a
program that holds four million integers, two million floats, a 500{,}000-entry map and 300{,}000 objects
drops from 162\,MB to 97\,MB (40.1\%). The small benchmarks stay at the process's fixed floor of about
17\,MB. We therefore keep 16-byte values as the default and offer NaN boxing as a build option for
memory-bound use. The general lesson is that once instructions are typed, a compact value representation
no longer pays for itself in speed and must be justified by memory.

\begin{table}[t]
\centering
\caption{NaN-boxed (8-byte) against 16-byte values: change in time (with 95\% CI), instructions, cycles
and peak memory; positive means the 8-byte build is slower or larger}
\label{tab:nanbox}
\scriptsize
\setlength{\tabcolsep}{3pt}
\begin{tabular}{@{}l r c r r r@{}}
\toprule
& \multicolumn{2}{c}{cycles (\%)} & instr. & \multicolumn{2}{c}{peak memory} \\
\cmidrule(lr){2-3}\cmidrule(l){5-6}
Benchmark & $\Delta$ & 95\% CI & $\Delta$\% & 16\,B (MB) & $\Delta$\% \\
\midrule
\texttt{cart} & +6.2 & [+5.0, +9.8] & +6.1 & 17.3 & 0.0 \\
\texttt{collatz} & +16.4 & [+16.1, +17.0] & +21.2 & 17.3 & 0.0 \\
\texttt{dispatch} & -5.3 & [-5.5, -5.1] & -1.7 & 17.3 & 0.0 \\
\texttt{fib} & -0.8 & [-1.7, +0.7] & +8.2 & 17.3 & 0.0 \\
\texttt{jsondoc} & -4.4 & [-10.4, +1.6] & +0.5 & 57.0 & -11.6 \\
\texttt{lists} & +3.4 & [+2.5, +8.3] & +15.3 & 17.3 & 0.0 \\
\texttt{loop} & -2.6 & [-2.8, -2.6] & +22.9 & 17.3 & 0.0 \\
\texttt{mandelbrot} & +1.3 & [+1.0, +1.6] & -8.7 & 17.3 & 0.0 \\
\texttt{strings} & +1.4 & [+0.9, +1.9] & +4.4 & 17.3 & 0.0 \\
\texttt{textbuild} & -8.7 & [-9.2, -8.2] & -0.3 & 28.5 & -16.0 \\
\texttt{words} & -5.1 & [-6.5, -1.6] & +2.0 & 170.0 & -9.0 \\
\midrule
geo.\ mean & 0.0 & & +6.0 & & -3.5 \\
\bottomrule
\end{tabular}

\end{table}

\subsection{RQ5: threats to validity}\label{sec:eval-threats}
\emph{Measurement noise.} The median absolute deviation of repeated runs is \nmedianSpread\% of the
median for the typical configuration and at most \nmaxSpread\%. The confidence intervals in
\cref{tab:speedup,tab:nanbox} include this variation. The machine is a development laptop rather than a
dedicated server: its clock frequency follows the power governor and could not be fixed, and an editor
and a browser ran alongside the measurements. We therefore measure core cycles rather than time
(\cref{sec:eval-method}), pin every run to one performance core and interleave configurations in random
order, so interference widens intervals but does not favour any configuration. Instruction counts, which
carry the main argument of RQ2, are insensitive to all of this. The scripts reproduce every number from a
clean checkout, and we intend to repeat the measurements on a dedicated machine with a fixed frequency.

\emph{Code placement.} Changing an unrelated part of a program can move the interpreter loop in memory
and change its speed \cite{mytkowicz2009,curtsinger2013}. During development we observed differences of up
to 15\% in cycles between builds of identical VM code whose loops started 32 bytes apart. Effects smaller
than this, such as the 1--3\% differences between adjacent stages on library-bound benchmarks, should not be
read as real. Instruction counts are unaffected, and the large steps in \cref{tab:speedup} exceed this
range by an order of magnitude.

\emph{Construct validity.} Stage T1 is a release, and so contains every other change made between 2.1.4
and 2.2.0, not only the specialisations; the later stages are single changes. Each sample includes
process start-up and compilation, which favours short-running benchmarks for \plum and against Node.js's
JIT. The suite has eleven programs, written by the \plum authors with twins in Python and JavaScript; Lua
was not available on the measurement machine.

\emph{External validity.} The results come from one processor family and one compiler. The NaN-boxing
results in particular depend on how the C compiler lays out the interpreter loop, and may differ with
other compilers or with profile-guided builds.

\section{Conclusion and Future Scope}\label{sec:conclusion}

We set out to measure how far a bytecode interpreter can go when every specialisation is chosen by the
compiler from facts the type checker has already proven, in a VM that manages memory by reference
counting and never changes its code at run time. Organised by the fact that licenses them, local type
facts, whole-program facts, ownership facts and representation choices, ten specialisations
reduce the instructions a program executes by a geometric mean of \ngeoInstrRatio$\times$ and make
\plum \ngeoFinal$\times$ faster than its own baseline across eleven benchmarks (95\% CI
\ngeoFinalLo--\ngeoFinalHi), with no guards, no fallback paths and no warm-up; the result is
\ngeoVsPy$\times$ faster than CPython~3.14 and \ngeoVsNodeJitless$\times$ faster than Node.js without its
JIT on the same programs. The gains follow the cost model of \cref{sec:model}: they are largest where
dispatch, operand traffic and calls dominate, and small where library work does, and the one
specialisation that did not pay, NaN boxing, failed for the reason the model predicts, since typing had
already removed the tag checks it would have made cheaper, while its memory saving remains real; and the
largest single effect came from the C compiler's code generation, which only measurement could reveal. As
future scope, a register form for arithmetic on locals \cite{shi2008,lua5}, which our prototype puts at
3--11\%, belongs in a re-encoding of the instruction set rather than a separate virtual machine;
borrowed parameters remain open where they conflict with moves; isolates will let several threads share the specialised code without locks; and a native
compiler will test how much of the benefit carries over from interpretation to compiled code. The
compiler, virtual machine and benchmarks are open source in the \plum repository \cite{plumlang}, and
the measurement scripts and raw data behind every number in this paper are in its artifact \cite{artifact}.

\bibliographystyle{IEEEtran}
\bibliography{refs}

\end{document}